# Meniscus at the wetted substrate in the Landau-Levich problem: transition from the non-removable thin liquid film regime to the Landau-Levich-Derjaguin regime

L. Pekker

FujiFilm Dimatix, Inc., New Hampshire 03766, USA

## ABSTRACT

I construct a novel model describing the shape of the meniscus at the wetted substrate withdrawn from the liquid bath. I show that at extremely low capillary numbers the thickness of the film pulled from the liquid bath is slightly larger than the thickness of the non-removable thin liquid film $h^*$, a few nanometers; at the stationary substrate (zero capillary number) the substrate is covered by the non-removable thin liquid film. The non-removable thin liquid film covering the substrate is governed by intermolecular forces between liquid and solid molecules, which I describe using a modified disjoining pressure approximation. The model predicts the existence of two regimes beyond a certain critical capillary number. In the first regime the thickness of the pulled film remains close to $h^*$, while in the second regime the thickness is well described by Landau-Levich-Derjaguin theory. When the capillary number becomes large enough, only the Landau-Levich-Derjaguin regime exists. I also show that in the case of the substrate pushing into the liquid bath, the thickness of the film covering the substrate becomes smaller than $h^*$.

# I. INTRODUCTION

In their classical papers, Landau and Levich [1] and Derjaguin [2] developed a simple model to determine the thickness of the liquid film coating a substrate as it is withdrawn from a liquid bath. The substrate is withdrawn at a sufficiently low velocity, $u$ (i.e., at a small capillary number, see Figure 1) such that the film thickness $h_\infty$,

$$h_\infty = 0.94(Ca)^{2/3}\sqrt{\frac{\gamma}{\rho g}} \tag{1}$$

is much smaller than the characteristic length scale of the meniscus $\sqrt{\gamma/(\rho\, g)}$, where $\mu$, $\gamma$, $\rho$ are the liquid viscosity, surface tension, and mass density respectively, $g$ is the gravitation constant and $Ca = \mu u/\gamma$ is the capillary number. It is important to note that their model assumes that the dragged film, Fig. 1, is much thicker than the characteristic range of the intermolecular interaction between molecules of the liquid and the solid which is a few $h^*$; $h^*$ is the thickness of the equilibrium non-removable thin liquid film, a few nanometers. In work [3-6], the authors consider a dry substrate being withdrawn from the liquid bath. To allow the contact line move, they introduce a slip length. They show that, at small capillary numbers, the meniscus rises beneath the moving contact line while the rest of the substrate remains dry. In [6], the authors predict the existence of a critical capillary number. Below this value, they obtain two solutions, both with moving contact line. Above it, only one solution exists: film deposition, with no contact line.

In this paper, I develop a steady-state model to calculate the meniscus profile $h(z)$, and the thickness of the film far from the bath ($h_\infty$, see Fig. 1) at the wetted substrate. In contrast to the Landau-Levich model and models [3-6], my model accounts for the liquid-solid intermolecular interaction. These interactions are described by the Lennard-Jones type potential with a short-range repulsive term and a long-range decaying attraction term. I consider these interactions in the framework of disjoining pressure approximation [7-9]. Therefore, my model can describe both the Landau-Levich thick-film regime and the non-removable thin-liquid regime sustained by the intermolecular interaction between the solid and the liquid. I show that at sufficiently low substrate velocities, both film regimes can exist. As the substrate velocity increases, the non-removable thin-liquid branch disappears above a threshold, and only the Landau-Levich thick-film branch exists.

In Section II, I examine the shape of the meniscus at the wetted vertical substrate, being (a) withdrawn from the liquid bath ($u > 0$), (b) pushed into the liquid bath ($u < 0$), and (c) at the stationary substrate ($u = 0$) in the non-removable thin-liquid regime. The Landau-Levich-Derjaguin regime, in which the thickness of the film dragged from the liquid bath is much thicker than $h^*$, is considered in Section III. Concluding remarks are presented in Section IV.

## II. MENISCUS AT THE WETTED VERTICAL SUBSTRATE, THE NON-REMOVABLE THIN-LIQUID FILM

In the framework of the standard long-wave thin-film model [7-9] (a paraxial approximation of the Navier-Stokes equations at the flat substrate), the equation describing the thickness of the film, $h(z)$, covering the moving wetted substrate, in Fig. 1 $u > 0$, is

$$3\mu\left(\frac{\partial h}{\partial t} + u\frac{\partial h}{\partial z}\right) = -\frac{\partial}{\partial z}\left(h^3\left(-\rho g + \frac{\partial}{\partial z}\left(\gamma\,\kappa + \chi\left(\left(\frac{h^*}{h}\right)^m - \left(\frac{h^*}{h}\right)^n\right)\right)\right)\right) \tag{2}$$

$$\text{where } \kappa = \frac{\partial^2 h}{\partial z^2} \tag{3}$$

The last term in the right-hand-side of Eq. (2) is the disjoining pressure associated with intermolecular force model parameters $\chi = A/(h^*)^3$, $h^*$, $m$, and $n$ [10]. Here, $A$ is the Hamaker constant, $h^*$ is the equilibrium thickness of the non-removable thin film, and $m$ and $n$ parametrize how the disjoining pressure depends on film thickness, with $m$ corresponding to the short-range repulsive forces and $n$, to the long-range attraction forces, $m > n$. It should be emphasized that, in Eq. (3), the denominator in the surface-curvature formula, Eq. (4), is approximated as unity under the long-wave thin-film model assumption that $|\partial h/\partial z| \ll 1$.

To be consistent with equilibrium contact angle works [11, 12], in this paper, I will use the surface curvature in the form of Eq. (4),

$$\kappa = \frac{\frac{\partial^2 h}{\partial z^2}}{\left(1+\left(\frac{\partial h}{\partial z}\right)^2\right)^{3/2}} \tag{4}$$

$$3\mu\left(\frac{\partial h}{\partial t} + u\frac{\partial h}{\partial z}\right) = -\frac{\partial}{\partial z}\left(h^3\left(-\rho g + \frac{\partial}{\partial z}\left(\gamma\frac{\frac{\partial^2 h}{\partial z^2}}{\left(1+\left(\frac{\partial h}{\partial z}\right)^2\right)^{3/2}} + \chi\left(\left(\frac{h^*}{h}\right)^m - \left(\frac{h^*}{h}\right)^n\right)\right)\right)\right) \tag{5}$$

Since I consider the steady-state case, $\partial h/\partial t = 0$, I can integrate Eq. (5) over $z$, which reduces Eq. (5) to the following form:

$$3\mu u(h - h_\infty) - \rho g\left(h^3 - {h_\infty}^3\right) + \gamma h^3 \frac{d}{dz}\left(\frac{\frac{d^2 h}{dz^2}}{\left(1+\left(\frac{dh}{dz}\right)^2\right)^{1.5}}\right) - \chi \frac{h^3}{h^*}\left(m\left(\frac{h^*}{h}\right)^{m+1} - n\left(\frac{h^*}{h}\right)^{n+1}\right)\frac{dh}{dz} = 0 \quad (6)$$

where $h_{z\to\infty} = h_\infty$, Fig. 1. Introducing the following set of dimensionless variables,

$$h = h^* H \quad z = \frac{1}{\left(\frac{\chi h^*}{\gamma}\right)^{1/2}} h^* Z \quad \alpha_u = \frac{3\mu u}{\gamma}\frac{1}{\left(\frac{\chi h^*}{\gamma}\right)^{3/2}} = \frac{3Ca}{\left(\frac{\chi h^*}{\gamma}\right)^{3/2}} \quad \alpha_f = \left(\frac{\rho g (h^*)^2}{\gamma}\right)\frac{1}{\left(\frac{\chi h^*}{\gamma}\right)^{3/2}} \quad \alpha_l = \frac{\chi h^*}{\gamma} \quad (7)$$

Eq. (6) turns into the following form

$$\alpha_u \frac{(H - H_\infty)}{H^3} - \alpha_f\left(1 - \frac{{H_\infty}^3}{H^3}\right) + \frac{d}{dZ}\left(\frac{\frac{d^2 H}{dZ^2}}{\left(1+\alpha_l\left(\frac{dH}{dZ}\right)^2\right)^{1.5}}\right) - \left(m\left(\frac{1}{H}\right)^{m+1} - n\left(\frac{1}{H}\right)^{n+1}\right)\frac{dH}{dZ} = 0 \quad . \quad (8)$$

Thus, the long-wave approximation is valid when $\alpha_l(dH/dz)^2 \ll 1$.The boundary conditions for Eq. (8), Fig. 2, are

$$H(Z)_{Z\to\infty} = H_\infty \qquad H(Z)_{Z\to\tilde{Z}} = \infty \qquad \left(\frac{dH(Z)}{dZ}\right)_{Z\to\tilde{Z}} = \infty \qquad (9)$$

$$\tilde{H}(X)_{X\to H_\infty} = \infty \qquad \tilde{H}(X)_{X\to\infty} = 0 \qquad \left(\frac{d\tilde{H}(X)}{dX}\right)_{X\to\infty} = 0 \qquad (10)$$

Here, in Eq. (9), $H(Z)$ is the position of the liquid surface (meniscus) above the Z-axis, and, in Eq. (10), $\tilde{H}(X)$ is the position of the meniscus above the level of the liquid in the bath, above $\tilde{Z}$ in Fig. 2.

Since using boundary conditions in Eqs. (9) or (10) is not practical, I linearized Eq. (8) near $H_\infty$ as $H(Z) = H_\infty + \Delta H \cdot e^{-kZ}$, Fig. 2, and solved it to obtain the following equation for k,

$$\frac{\alpha_u}{{H_\infty}^3} - \frac{3\alpha_f}{H_\infty} - k^3 + \left(\frac{m}{{H_\infty}^{m+1}} - \frac{n}{{H_\infty}^{n+1}}\right) k = 0 \qquad (11)$$

In the simulations, I use the largest root. This yields the following set of boundary conditions for Eq. (8), Fig. 2.:

$$(H)_{Z=0} = H_\infty + \Delta H \quad (dH/dZ)_{Z=0} = -k \cdot \Delta H \qquad (d^2H/dZ^2)_{Z=0} = k^2 \cdot \Delta H \, . \tag{12}$$

As shown in Appendix, Eq. (8) does not satisfy the third boundary condition in Eq. (9) that describes merging the meniscus with the liquid bath. The discrepancy arises because the long-wave thin-liquid model assumes a small slope, $\left|\frac{dh}{dz}\right| = \sqrt{\alpha_l} \left|\frac{dH}{dZ}\right| \ll 1$, that contradicts the third boundary condition in Eq. (9).

Let us first consider the case of withdrawing the substrate from the liquid bath, $\alpha_u > 0$. Following the Landau-Levich-Derjaguin [1, 2], I divide the model into two parts. In Part I, I solve Eq. (8) along with BCs (12) up to $Z = Z_0$, Fig. 3. I choose $Z_0$ sufficiently large such that $Z_0 \gg H_\infty$, and at $Z = Z_0$, the disjoining-pressure and liquid-substrate-friction terms in Eq. (8) are much smaller than the gravitation and surface tension terms. In Part II, I neglect the first and last terms in Eq. (8) (the meniscus shape is determined by the balance between the gravitational and surface tension forces), dropped $\frac{{H_\infty}^3}{H^3}$ in the second term of Eq. (8) and solve the obtained equation, requiring the meniscus profile and its first derivative to be continuous at $Z = Z_0$, and the meniscus to merge into the liquid bath as $X \to \infty$. Considering the meniscus profile as $\tilde{H}(X)$, as shown in Fig. 3, Eq. (8) becomes

$$\alpha_f \frac{d\tilde{H}(X)}{dX} = \frac{d}{dX} \left( \frac{\frac{d^2\tilde{H}(X)}{dX^2}}{\left( \left( \frac{d\tilde{H}(X)}{dX} \right)^2 + \alpha_l \right)^{1.5}} \right) \tag{13}$$

Deriving Eq, (13), I have used the relation $\frac{d\tilde{H}(X)}{dX} = \left( \frac{dH(Z)}{dZ} \right)^{-1}$ and noted that the denominator, $\left( 1 + \alpha_l \left( \frac{dH}{dZ} \right)^2 \right)^{3/2}$, in the third term of Eq. (8) is positive. Introducing, $\tilde{H}(X) = Z(X) - \tilde{Z}$, Fig. 3, and solving Eq. (13) with the following set of boundary conditions

$$\tilde{H}(X_0) = Z_0 - \tilde{Z} \quad \left( \frac{d\tilde{H}}{dX} \right)_{X=X_0} = \frac{1}{\left( \frac{dH(Z)}{dZ} \right)_{Z=Z_0}} \quad \tilde{H}(X \to \infty) = 0 \quad \left( \frac{d\tilde{H}}{dX} \right)_{X \to \infty} = 0 \tag{14}$$

yields

$$\alpha_f \frac{d\widetilde{H}}{dX} = \frac{d}{dX}\left(\frac{\frac{d^2\widetilde{H}}{dX^2}}{\left(\left(\frac{d\widetilde{H}}{dX}\right)^2+\alpha_l\right)^{1.5}}\right) \rightarrow \alpha_f \widetilde{H} = \frac{\frac{d^2\widetilde{H}}{dX^2}}{\left(\left(\frac{d\widetilde{H}}{dX}\right)^2+\alpha_l\right)^{1.5}} \rightarrow \alpha_f \widetilde{H}\frac{d\widetilde{H}}{dX} = \frac{\frac{d^2\widetilde{H}}{dX^2}}{\left(\left(\frac{d\widetilde{H}}{dX}\right)^2+\alpha_l\right)^{1.5}}\frac{d\widetilde{H}}{dX} \rightarrow$$

$$\rightarrow \alpha_f \frac{d}{dX}\left(\frac{\widetilde{H}^2}{2}\right) = -\frac{d}{dX}\left(\left(\left(\frac{d\widetilde{H}}{dX}\right)^2+\alpha_l\right)^{-1/2}\right) \rightarrow \alpha_f\left(\frac{\widetilde{H}^2}{2}\right) = -\frac{1}{\sqrt{\left(\frac{d\widetilde{H}}{dX}\right)^2+\alpha_l}} + C$$

Since $\widetilde{H}_{X\rightarrow\infty} = \left(\frac{d\widetilde{H}}{dX}\right)_{x\rightarrow\infty} = 0$, see BC. (14), I obtain that $C = \frac{1}{\sqrt{\alpha_l}}$ and

$$\alpha_f\left(\frac{\widetilde{H}^2}{2}\right) = -\frac{1}{\sqrt{\left(\frac{d\widetilde{H}}{dX}\right)^2+\alpha_l}} + \frac{1}{\sqrt{\alpha_l}} \quad . \tag{15}$$

Substituting the boundary condition $\left(\frac{d\widetilde{H}}{dX}\right)_{X=X_0}$ from Eq. (14) into Eq. (15), yields $\widetilde{H}_0 = \widetilde{H}(X_o)$, Fig. 3,

$$\widetilde{H}_0 = \widetilde{H}(X_0) = \left(\frac{2}{\alpha_f\sqrt{\alpha_l}} \cdot \left(1 - \frac{\sqrt{a_l}}{\sqrt{\left((d\widetilde{H}/dX)_{X=X_o}\right)^2+\alpha_l}}\right)\right)^{0.5} \quad . \tag{16}$$

Solving Eq. (15) for $\frac{d\widetilde{H}}{dX}$, I obtain an ordinary differential equation

$$\frac{d\widetilde{H}}{dX} = -\left(\frac{a_l}{\left(1-\sqrt{\alpha_l}\alpha_f\left(\frac{\widetilde{H}^2}{2}\right)\right)^2} - a_l\right)^{0.5} \quad , \tag{17}$$

which I solve with the boundary conditions given by Eq. (16).

Thus, $H_\infty$ is the only free parameter that must be specified in the first part of the model, Eqs. (7), (8) and (12). For fixed values of $\alpha_u$, $\alpha_f$, and $\alpha_l$, solving Eq. (8) with boundary conditions (12) shows that the meniscus width increases with an increase in $H_\infty$, reaching a maximum at a particular value of $H_\infty$ (a separatrix point), and then transitions to a droplet shape, as shown in Fig. 4. For this simulation, I used the liquid and disjoining-pressure parameters [10]: $\rho = 1000\ kg/m^3$, $\gamma = 0.02\ N/m$, $\mu = 10^{-3}\ Pa \cdot sec$, $\chi = 10^6 Pa$, $h^* = 10^{-9}m$, $m = 9$, $n = 3$, I also used $g = 9.8m/sec^2$ and $u = 3.2666 \cdot 10^{-4}m/sec$. Substituting these parameters into Eq. (7) gives $Ca = 1.633 \cdot 10^{-5}$, $\alpha_f = 4.3827 \cdot 10^{-11}$, $\alpha_u = 4.3827 \cdot 10^{-3}$ and $\alpha_l = 0.05$.

The result of numerical simulation of the model described by Eqs. (7), (8), (12), (16), (17) are presented in Figs. 5 – 7. The model parameters are taken from [10], as in Fig. 4, with $H_\infty = 1.0005309$, slightly below the separatrix value of $1.000531$, and $Z_0 = -21{,}405.4$. As shown in Fig. 5a, the model predicts a film dragged from the liquid bath whose thickness is close to that of the equilibrium non-removable thin liquid film. Fig. 5b shows that the long-wave model parameter $\alpha_l (dH/dZ)^2$ increases as the distance between the wall and the meniscus increases. The meniscus shape far from wall is shown in Fig. 6. For the chosen value of $Z_0$, at the interface of Parts I and II of the model, Fig. 3, the long-wave model parameter $\alpha_l (dH/dZ)^2$ is much less than unity. The liquid-substrate friction term, the first term in Eq. (8), and the disjoining-pressure term, the last term, are both much smaller than the gravitation term, i.e., the second term in Eq. (8). Thus, Part I transitions smoothly into Part II. The meniscus shape in dimensional variables is shown in Fig. 7. Extrapolating Eq. (15) to the wall gives an apparent contact angle with $tan(\theta) = 0.1865$, while the equilibrium contact angle [11, 12] is $tan(\theta_e) = 0.1964$. This is to be expected because the wall drags the liquid up from the bath. In the thick-film Landau-Levich-Derjaguin model, the apparent contact angle is zero. In my model, the total apparent meniscus height is 1.826 mm and, as shown in Fig. 3, comprises contributions from both Part I and Part II. To determine whether the choice of $Z_0$ affect the simulation results, I repeated the simulations with a large value, $Z_0 = 32108$. The results were unchanged and coincide with those shown in Figs. 6 and 7. As the wall velocity increases, the film thickness increases, the meniscus height increases, and the apparent contact angle decreases. For $\alpha_u = 0.01$ ($u = 7.453 \cdot 10^{-4}\ m/s$), $h_\infty = 1.001234 \cdot 10^{-9}$, $h_{men} = 1.841$ mm, and $tan(\theta) = 0.1717$.

However, the model becomes questionable at high wall velocities (large $\alpha_u$). As shown in Fig 8, for $\alpha_u = 0.043827$ ($u = 0.0032 m/sec$) and $H_\infty = 1.0060125$, which is slightly below the separatrix value, at $Z = Z_{cr}$, where the liquid-substrate friction term in Eq. (8) equals the gravitation term, the long-wave model parameter $\alpha_l (dH/dZ)^2$ equals 4, and the apparent contact angle is $tan\ (\theta) = 1.96$. Thus, the long-wave thin-film model assumption $|dh/dz| \ll 1$ is not satisfied. The chosen value of $H_\infty$ corresponds to the meniscus’s “maximum” width, Fig. 9. Thus, the simulations show that as the capillary number increases, the apparent contact angle initially decreases, as expected, but then reaches a minimum and begins to increase – a trend that appears suspicious. I therefore hypothesize that near the capillary number at which the apparent contact angle is minimal, the non-removable thin-liquid regime may become unstable, leaving only the Landau-Levich-Derjaguin regime realizable.

Now consider the stationary wall case, $\alpha_u = 0$. Eq. (8) then reduces to:

$$-\alpha_f \left(1 - \frac{{H_\infty}^3}{H^3}\right) + \frac{d}{dZ}\left(\frac{\frac{d^2 H}{dZ^2}}{\left(1 + \alpha_l \left(\frac{dH}{dZ}\right)^2\right)^{1.5}}\right) - \left(m \left(\frac{1}{H}\right)^{m+1} - n \left(\frac{1}{H}\right)^{n+1}\right)\frac{dH}{dZ} = 0 \tag{18}$$

I repeat the previous procedure to obtain the predicted meniscus shape at a stationary wall. It is interesting to note that within the long-wave model, the velocity profile in the film is fully developed. For $\alpha_u = 0$, sufficiently far from the liquid bath, the film is flat and the surface tension effects are negligible, Fig. 10. Thus, for $Z \gg 0$, the dimensionless velocity profile is given by:

$$V_z = -3\alpha_f H_\infty X \left(1 - \frac{1}{2}\frac{X}{H_\infty}\right) \tag{19}$$

Thus, for a stationary wall, the liquid flows toward the bath; this makes perfect physical sense: the vapor absorbed by the wall not only re-evaporated into the air but also drained toward the bath under gravity. As expected, the separatrix point occurs at $H_\infty = 1$.

The result of a numerical simulation for a stationary wall are shown in Figs. 11 – 13. The model parameters of the model are taken from [10], same as those used in Fig. 4, except that $\alpha_u = 0$ and $H_\infty = 0.999999$ (slightly below the separatrix value of 1) and $Z_0 = -1139.54$. The meniscus shape near the stationary wall is shown in Fig. 11. Because there is no friction between the liquid and the stationary wall, $Z_0$ in Fig. 12 is much smaller than in Fig. 6. At a stationary wall, the apparent contact angle is $tan(\theta_e) = 0.1932$ close to the equilibrium contact angle [11, 12] $tan(\theta_e) = 0.1964$, as expected. The meniscus shape far from the stationary wall is shown in Fig. 13. The meniscus height for stationary wall is $1.819$ mm and smaller than in the case of moving wall as expected; for $Ca = 1.633 \cdot 10^{-5}$ the meniscus heights are $1.826$ mm, Fig. 7. The classical expression for the meniscus heigh at a vertical wall, $h_{men} = \sqrt{2\gamma(1 - sin(\theta_e)/(\rho g)}$, gives $h_{men} = 1.815$ mm. The difference between this value and the calculated value may be attributed to the difference between the apparent contact angle and the equilibrium contact angle.

Now consider the case in which the substrate is pushing substrate into the liquid bath, so that $\alpha_u < 0$. The meniscus shapes far from the liquid bath and far from the wall are shown in Figs. 14 and 15, respectively. In both figures, curve A corresponds to $\alpha_u = -0.438269$ ($u = -0.0326667\ m/s$), and curve B to $\alpha_u = -0.00438269$ ($u = -0.000326667\ m/s$). As expected, in both cases the film thickness is smaller than in the case of a stationary wall, Fig. 14. Also, as expected, increasing the wall velocity decreases the meniscus height and increases the apparent contact angle, Fig. 15. It should be noted that, at high wall velocity, the long-wave model parameter $1 + \alpha_l(dH/dZ)^2$ at the interface between Parts I and II is 1.94, and, therefore, the predicted meniscus height is not very accurate. At low wall velocity, this parameter is 1.11. However, unlike the case of a wall withdrawing from the liquid bath, where the thickness of the film drawn from the bath can greatly exceed that of the non-removable thin liquid film, the Landau-Levich-Derjaguin regime (see Section III), the film thickness on a wet substrate pushed into the bath, cannot, of course, exceed $h^*$.

## III. MENISCUS AT THE WETTED VERTICAL SUBSTRATE, THE LANDAU-LEVICH-DERJAGUIN FILM

As shown in classical works [1, 2] the wetted substrate withdrawn from the liquid bath can entrain a film much thicker than the non-removable residual liquid film. The simple formula derived in [1,2] relating film thickness to substrate withdrawn velocity,

$$h_\infty = 0.94 \left(\frac{\mu u}{\gamma}\right)^{2/3} \sqrt{\frac{\gamma}{\rho g}} \quad , \tag{20}$$

has been widely used in the paint-coating industry. In this section, I show that the new model also admits a solution corresponding to the Landau-Levich-Derjaguin film. Since the thickness of the film is assumed to be much larger than the thickness of the non-removable film, $h_\infty \gg h^*$, Eqs. (8) and (11) reduces to the following forms:

$$\alpha_u \frac{(H - H_\infty)}{H^3} - \alpha_f \left(1 - \frac{{H_\infty}^3}{H^3}\right) + \frac{d}{dZ}\left(\frac{\frac{d^2 H}{dZ^2}}{\left(1 + \alpha_l \left(\frac{dH}{dZ}\right)^2\right)^{1.5}}\right) = 0 \quad . \tag{21}$$

$$\frac{\alpha_u}{{H_\infty}^3} - \frac{3\alpha_f}{H_\infty} - k^3 = 0 \tag{22}$$

In Eq. (21), I have omitted the negligibly small disjoining-pressure term from Eq. (8). The results of numerical simulations of the model described by Eqs. (7), (21), (22), (12), (16), (17) are presented in Figs. 16 – 18. Fig. 16 shows that solving Eq. (21) with boundary condition (12) and fixed values of $\alpha_u$, $\alpha_f$, and $\alpha_l$, the width of the meniscus increases with $H_\infty$, reaches a maximum at a particular value of $H_\infty$ (the separatrix point) and then transitions to a droplet shape, as in Fig. 4. In this simulation, I used the same values of $\alpha_u$ and $\alpha_f$ as in Fig. 4.

In Figs. 17 and 18, $H_\infty = 866.4$, slightly below the bifurcation value of 866.5, and $Z_0 = -163,740$. Fig. 17 shows the meniscus shape far from the wall. For this value of $Z_0$, both the long-wave model parameter $\alpha_l(dH/dZ)^2$ and the ratio of the liquid-wall friction term to the gravitation term (the first term divided by the second one in Eq. (19)) are much less than unity at the interface between Parts I and II. The curves for the two parts of the model therefore overlap, indicating that Part I transitions smoothly into Part II. The meniscus shape in dimensional variables is shown in Fig. 18. Extrapolating Eq. (12) to the wall gives an apparent contact angle with $tan(\theta) = 0.06806$ and an apparent meniscus height of 2.088 mm. Compared with the values for the non-removable thin liquid film at the same wall velocity, considered in Section II, the apparent contact angle is much smaller and the meniscus height is larger. This is expected because $H_\infty \gg 1$. As the wall velocity increases, both the height of the meniscus and the thickness of the film increase, while the apparent contact angle decrease.

It is worth recalling that the Landau-Levich-Derjaguin model assumes a zero apparent contact angle and a meniscus height independent of the wall velocity, $h_{men} = \sqrt{2\gamma/\rho g}$. Substituting the data into Eq. (20) gives $H_\infty = 864.63$ and the meniscus height of 2.02mm. Because the authors of Refs. [1,2] do not account for the effect of drag on the meniscus height, where my model does, their reported value of $h_{men}$ is smaller than that obtained in our simulation. As shown in Fig. 3, the apparent total meniscus height comprises contributions from both Part I and Part II. In contrast, Refs. [1, 2] account only for $\widetilde{H}_0$, assuming a zero contact angle. At extremely small capillary numbers, when Eq. (20) predicts $h_\infty \sim h^*$, the Landau-Levich-Derjaguin model is no longer applicable.

# IV. CONCLUDING REMARKS

In this article, I developed a novel model for the film entrained by a wetted vertical substrate as it is withdrawn from the liquid bath. In the model, I account for intermolecular interaction between solid and liquid molecules using the disjoining-pressure approximation. This enables the model to describe both regimes: a non-removable thin-film (NRTLF) regime, in which the film thickness is on the order of that of a non-removable thin liquid film thickness $h^*$, and a thick Landau–Levich–Derjaguin (LLD) regime, in which the film is much thicker. In the first regime, the disjoining pressure is essential, whereas in the LLD regime, its contribution is negligibly small. At extremely small capillary numbers, when the thickness of LLD film approaches $h^*$, the Landau-Levich-Derjaguin theory is no longer applicable. As the capillary number increases and $\alpha_u$ exceeds 0.002, the NRTLF regime becomes questionable and may not be realized.

The model predicts that in the LLD regime, the meniscus height increases and apparent contact angle decreases with an increase in the substrate velocity, which is physically plausible. In contrast, the Landau-Levich-Derjaguin theory assumes that the meniscus height and apparent contact angle are constant, independent of the capillary number.

The paper also considers the case of a stationary wall and the substrate being pushed into a liquid bath. As expected, in the stationary-wall case, the film thickness equals the equilibrium thickness of the non-removable film, and the apparent contact angle equals the equilibrium contact angle. As the substrate velocity increases, the meniscus height decreases and the apparent contact angles increases, while the film thickness slightly decreases remaining below $h^*$, which is consistent with physical expectations.

Finally, I would like to note that the proposed model can be validated numerically using direct Navier-Stokes simulations that include disjoining pressure to capture the thickness of the none-removable thin liquid film. Because the film is only a few nanometers thick, whereas the meniscus is several millimeters scale, resolving both scales makes these simulations computationally intensive. Measuring the thickness of the film in NRTLF regime is extremely challenging. However, because the contact angle is zero in the LLD regime, a measured contact angle greater than zero at the moving wall would indicate the presence of the NRTLF regime.

In future work, I plan to develop a time-dependent model describing the shape of the meniscus at the wetted substrate withdrawn from the liquid bath, in order to investigate the transition from the NRTLF regime to the LLD regime.

## ACKNOWLEDGEMENTS

The author would like to express his sincere gratitude to Daniel Barnett for his kind support of this project and to Raj Gupta, David Pekker, James Myrick, Sean Cahill, and Alexander Alekseenko for very fruitful discussions. The author would like also to acknowledge the support of FujiFilm Dimatix in conducting this research.

## APPENDIX

To determine whether Eq. (8) can satisfy the bath boundary conditions, I rewrite it in terms of the $(H, X)$-variables (Eq. A1) where $H$ is the position of the meniscus relative to the X-axis, Fig. A1.

$$\alpha_u \left(\frac{1}{X^2} - \frac{H_\infty}{X^3}\right) \frac{dH}{dX} - \alpha_f \left(1 - \frac{{H_\infty}^3}{X^3}\right) \frac{dH}{dX} + \frac{d}{dX} \left( \frac{\frac{d^2 H}{dX^2}}{\left(\alpha_l + \left(\frac{dH}{dX}\right)^2\right)^{1.5}} \right) - \left( m \left(\frac{1}{X}\right)^{m+1} - n \left(\frac{1}{X}\right)^{n+1} \right) = 0 \qquad \text{(A.1)}$$

The bath boundary conditions for Eq. (A.1) are, Fig. A1,

$$H(X)_{X \to \infty} = \tilde{Z} \qquad \left(\frac{dH(X)}{dX}\right)_{X \to \infty} = 0 \qquad \text{(A.2)}$$

Here, we show that no solution of Eq. (A1) can satisfy these boundary conditions. In particular, for $X_0 \gg 1$, the solution near $X = X_0$ is necessarily parabolic: $H(X)$ reaches a minimal and then increases again, as shown in Eq. (A.3).

$$H(X) = H_o + \frac{b}{2}(X - X_0)^2 \tag{A.3}$$

To prove this statement, I solve Eq. (8) along with the boundary conditions in Eq. (12), using the parameters values specified in Figs. 5 – 7 up to $Z = Z_0$. Here $(Z_0, X_0)$ is the transition point between Model I and Model II (Fig. 6). I then solve Eq. (A.1) for $X > X_0$ imposing continuity of $H$, $dH/dZ$, and $d^2H/dZ^2$ at $Z = Z_0$. The simulation results are shown in Fig. A2. They indicate that, far from the wall, the solution of Eq. (8) is parabolic, as in Eq. (A3), and, therefore, does not satisfy bath boundary conditions. This discrepancy arises because the long-wave thin-liquid model assumes a small slope, $\left|\frac{dh}{dz}\right| = \sqrt{\alpha_l}\left|\frac{dH}{dZ}\right| \ll 1$, which is incompatible with the third boundary condition in Eq. (9).

However, if the disjoining-pressure and liquid-substrate-friction terms and ${H_\infty}^3/X^3$ in the second term are omitted from Eq. (A.1), the resulting equation admits a solution corresponding to the bath:

$$\alpha_f \frac{dH}{dX} - \frac{1}{{\alpha_l}^{1.5}} \frac{d^3H}{dX^3} = 0 \quad H(X > b) = \tilde{Z} + \Delta H \cdot e^{-\varepsilon(X-b)} \quad \varepsilon = \sqrt{\frac{\alpha_f}{{\alpha_l}^{1.5}}} \qquad . \tag{A.4}$$

In deriving Eq. (A.4), I assume that $\Delta H \ll 1$ and $b \gg 1$. These assumptions apply when the meniscus surface merges the liquid level in the bath, as shown in Fig. A1.

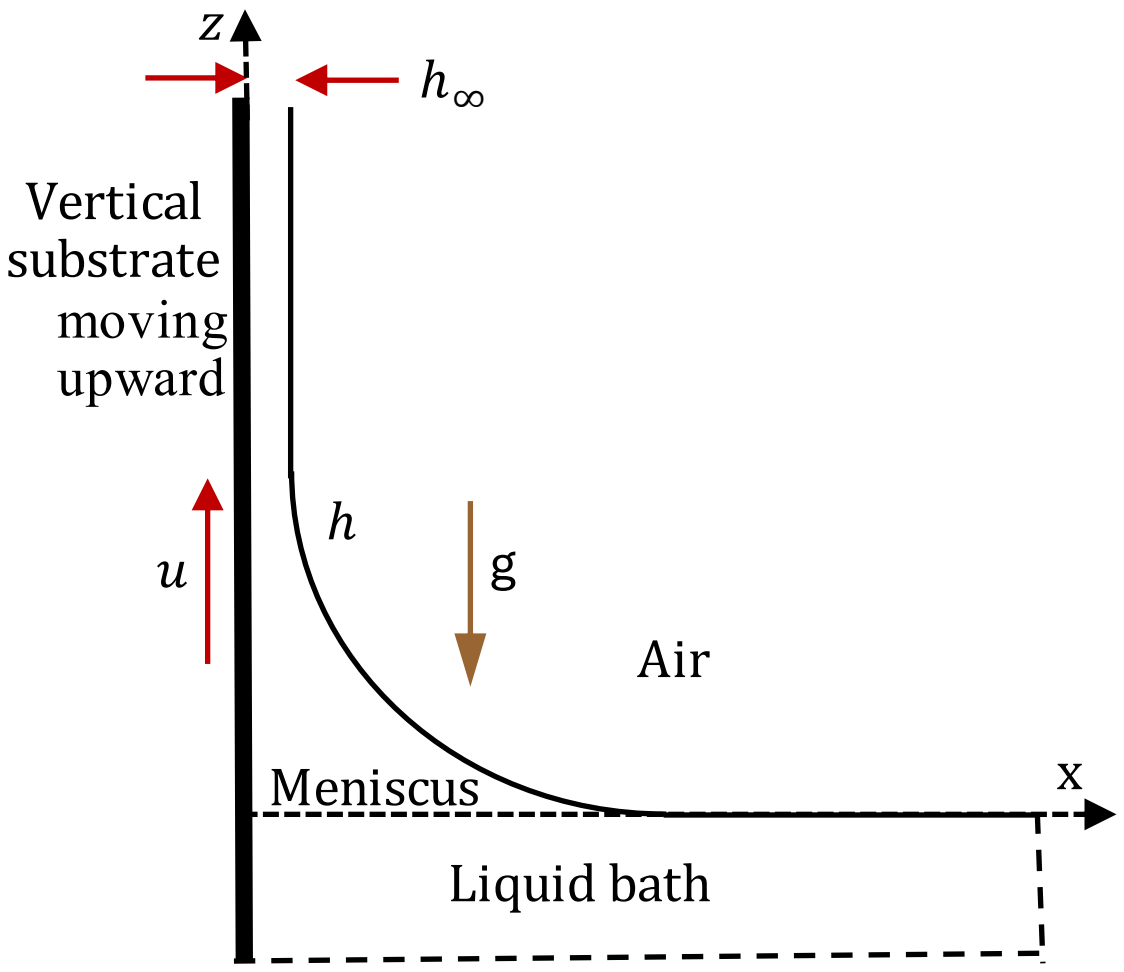

FIG. 1. Schematics of the Landau-Levich-Derjaguin problem. The wetted vertical substrate is withdrawing out from the liquid bath with velocity u.

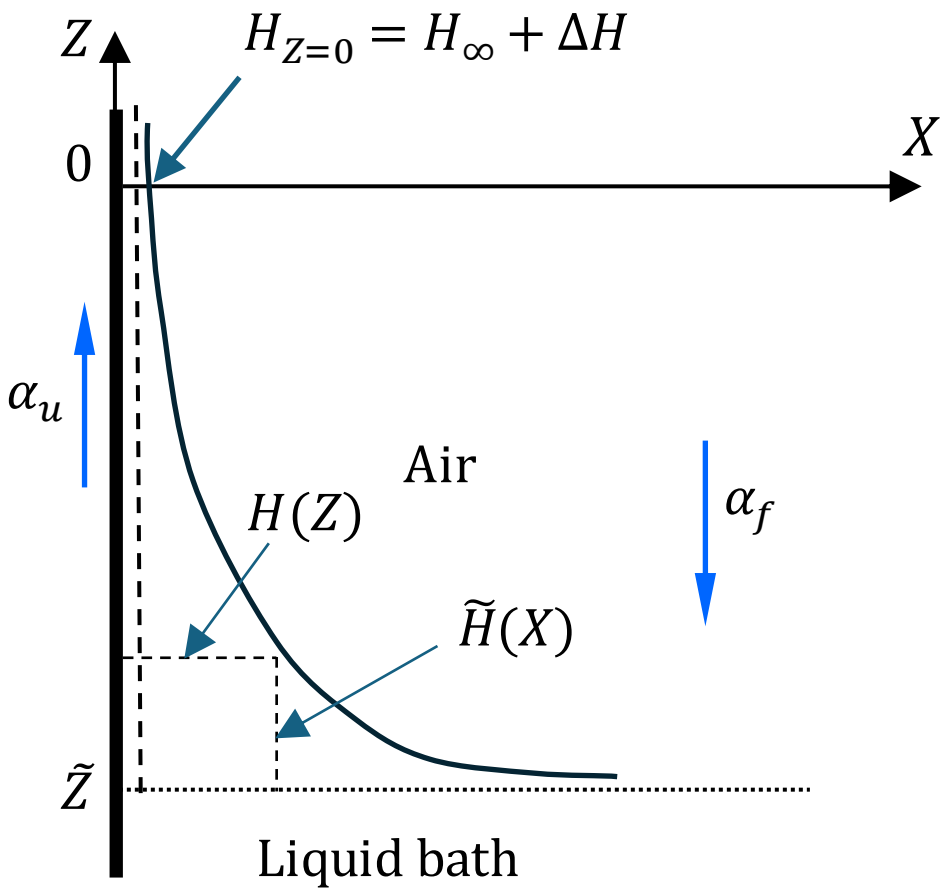

FIG. 2. Schematics of the Landau-Levich-Derjaguin problem in dimensionless variables, $\tilde{Z}$ is the position of the liquid bath. The thickness of the film at $Z = 0$ (position of the liquid surface above the moving substrate) is $H_\infty + \Delta H$.

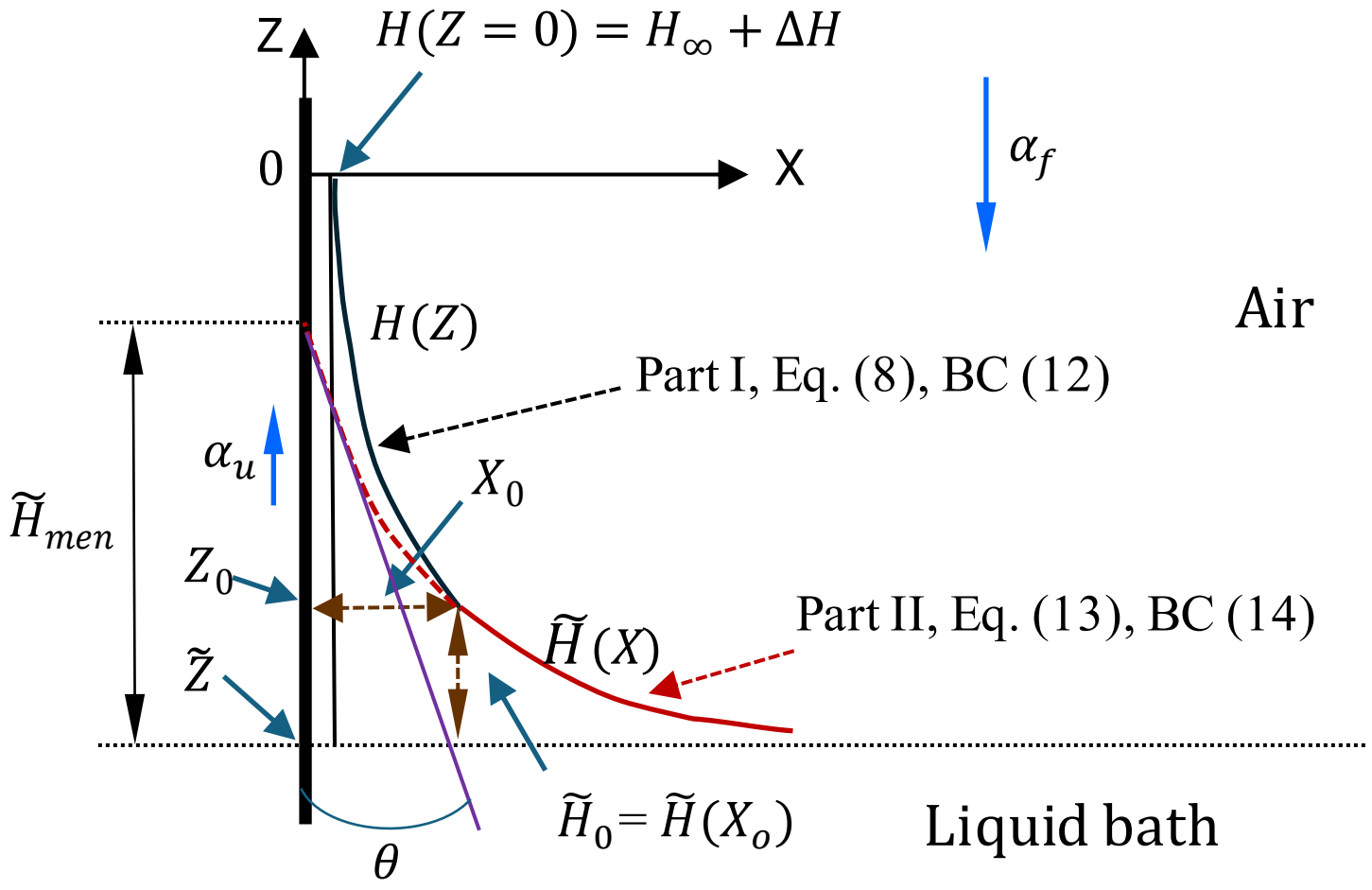

FIG. 3. The model is divided into parts: Part I ($Z_0 < Z < 0$) described by Eq. (8) with boundary conditions (12); Part II ($Z_0 > Z > \tilde{Z}$) described by Eq. (13) with boundary conditions (14); $\tilde{Z}$ denotes the vertical position of the liquid bath level, and $\tilde{H}_0$ is the meniscus height above the liquid bath level at distance $X_0$ from the substrate; the red-broken line is the approximation of the red curve using Eq. (13) with boundary conditions (14) up to the wall; $\tilde{H}_{men}$ is the apparent meniscus height, and $\theta$ is the apparent contact angle.

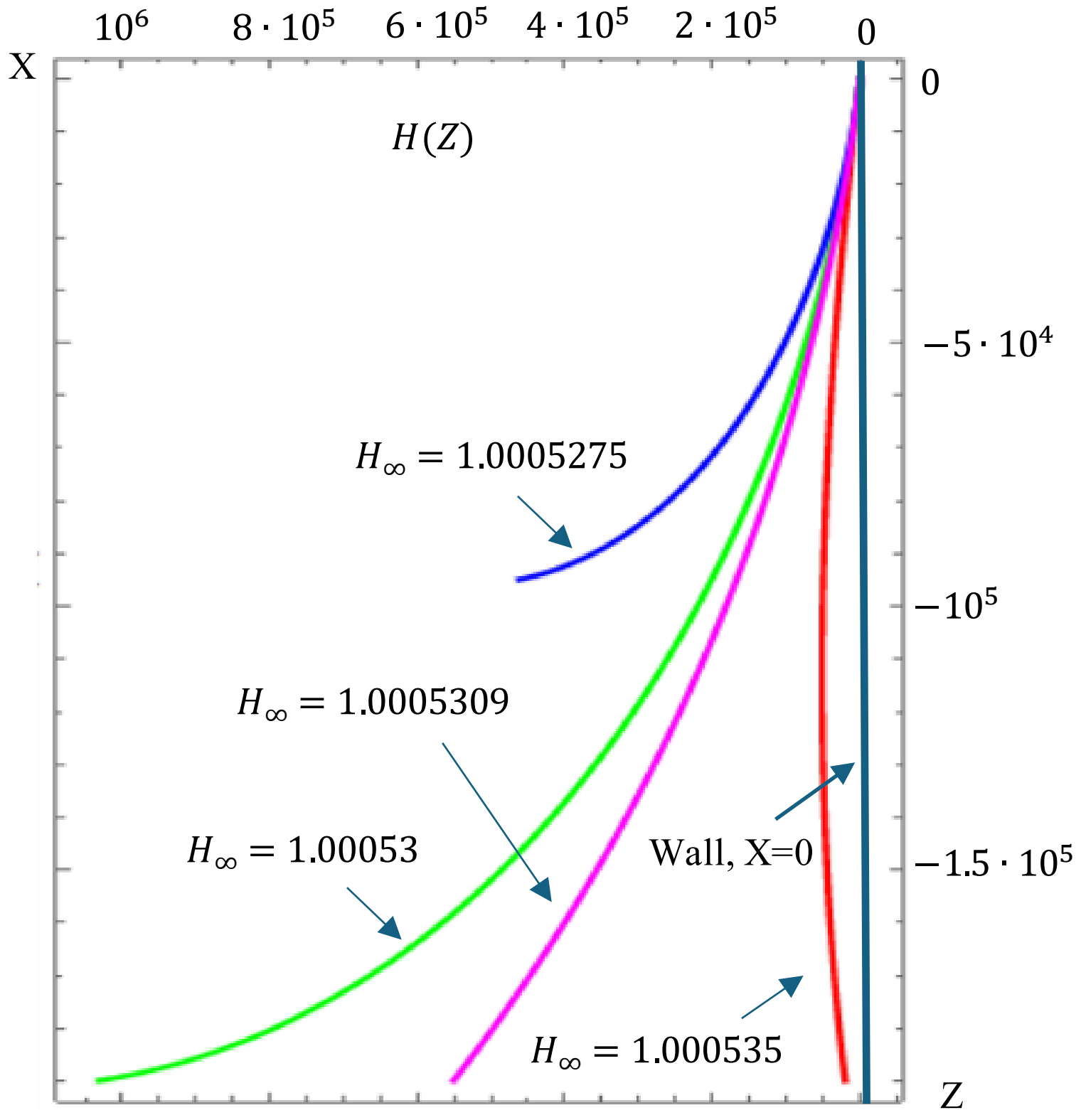

FIG. 4. Solutions of Eq. (8) with boundary condition (12) and $\alpha_u = 4.3827 \cdot 10^{-3}$ for different $H_\infty$; $H_\infty = 1.000531$ is a separatrix point: for $H_\infty > 1.000531$ the solution has a “droplet” like shape, and for $H_\infty < 1.000531$ “meniscus” like.

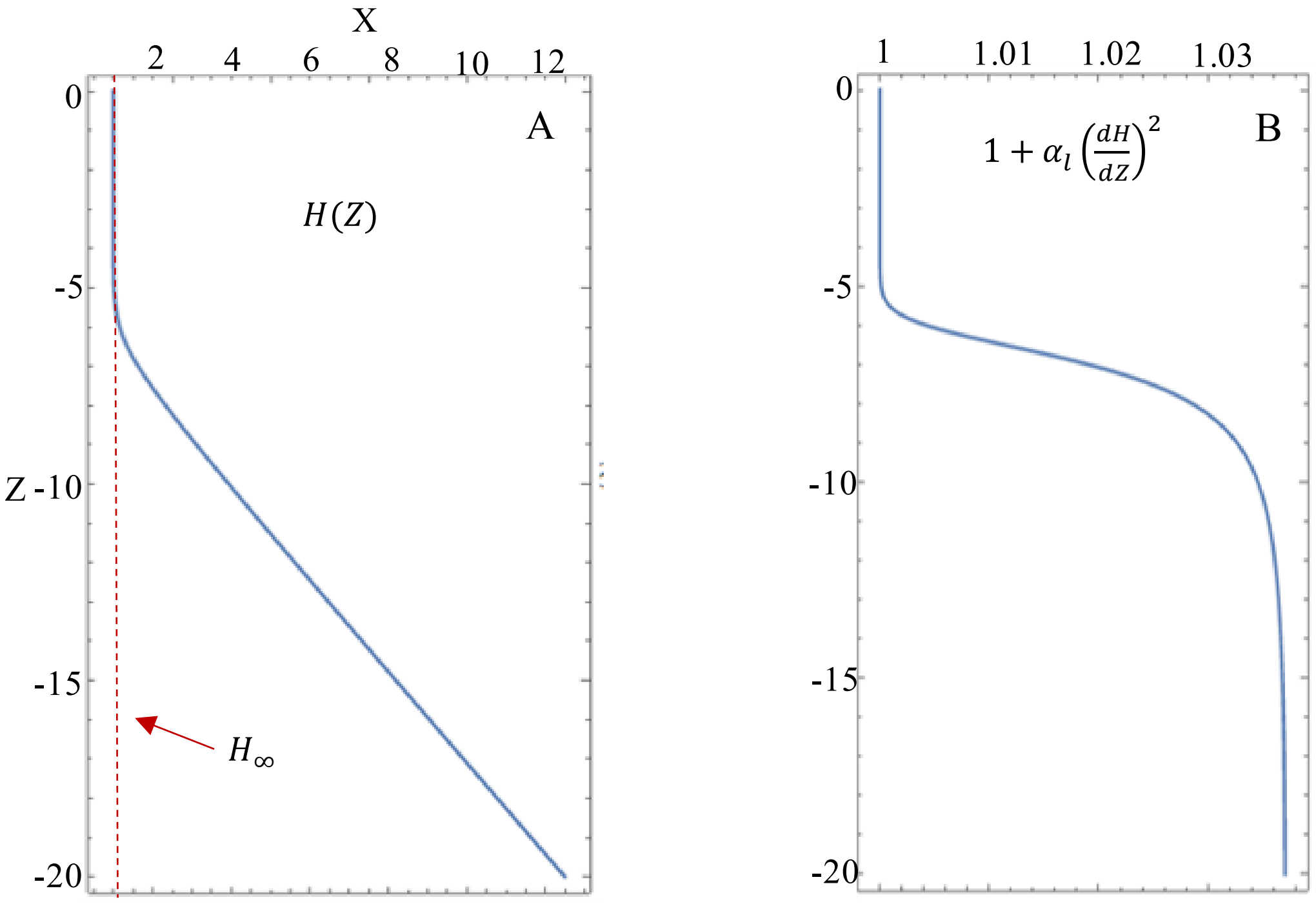

FIG. 5. Shape of the meniscus at the wall in dimensionless variables - A; and the long-wave model parameter – B, $\alpha_u = 4.3827 \cdot 10^{-3}$, $H_\infty = 1.0005309$, Part 1**.**

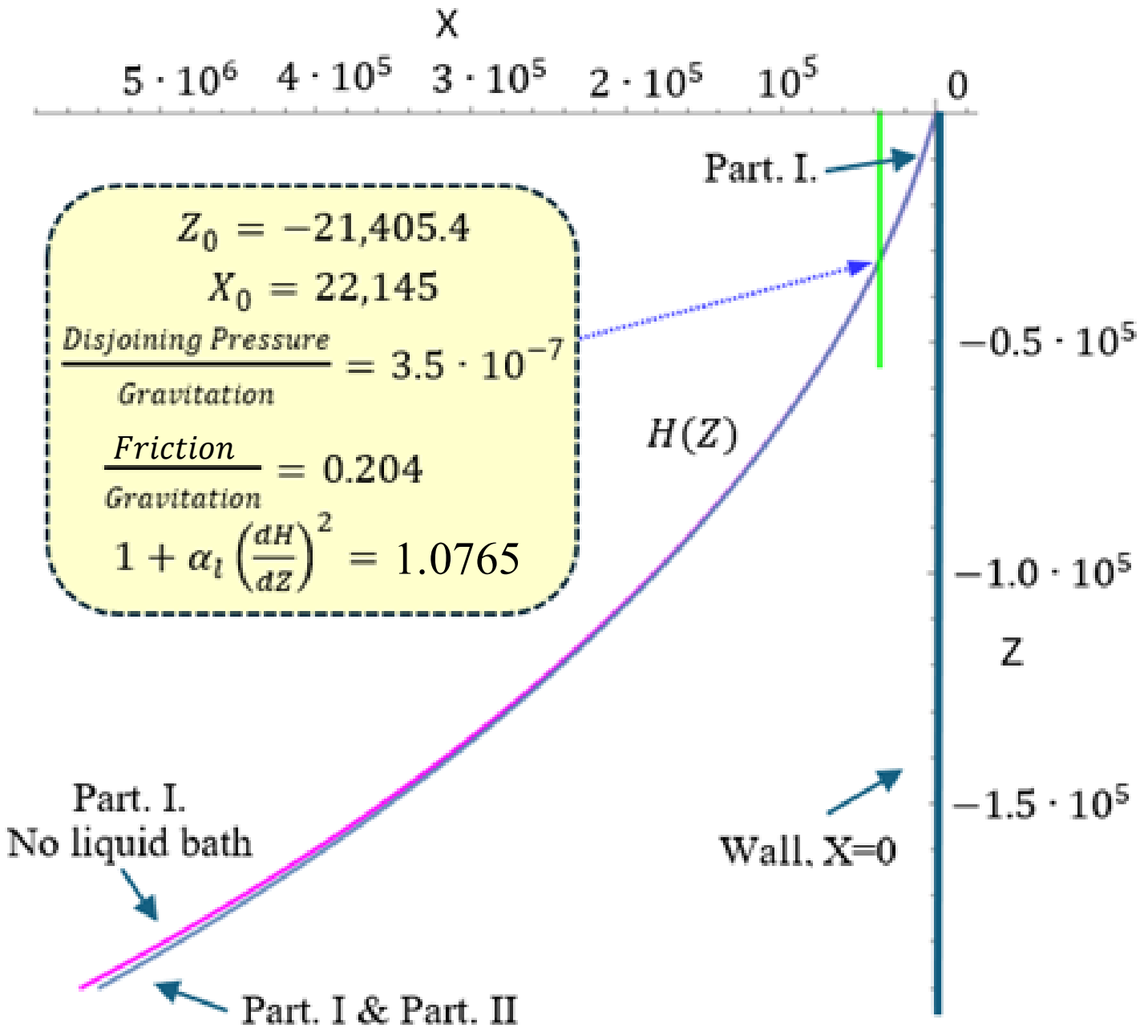

FIG 6. The shape of the meniscus far from the wall in dimensionless variables, $\alpha_u = 4.3827 \cdot 10^{-3}, H_\infty = 1.0005309$: Part I - magenta curve and Part 2 – blue curve; $Z_0$ and $X_0$ – the interface between Models I and II, Fig. 3; in the yellow box, parameters of the model at the model interface point.

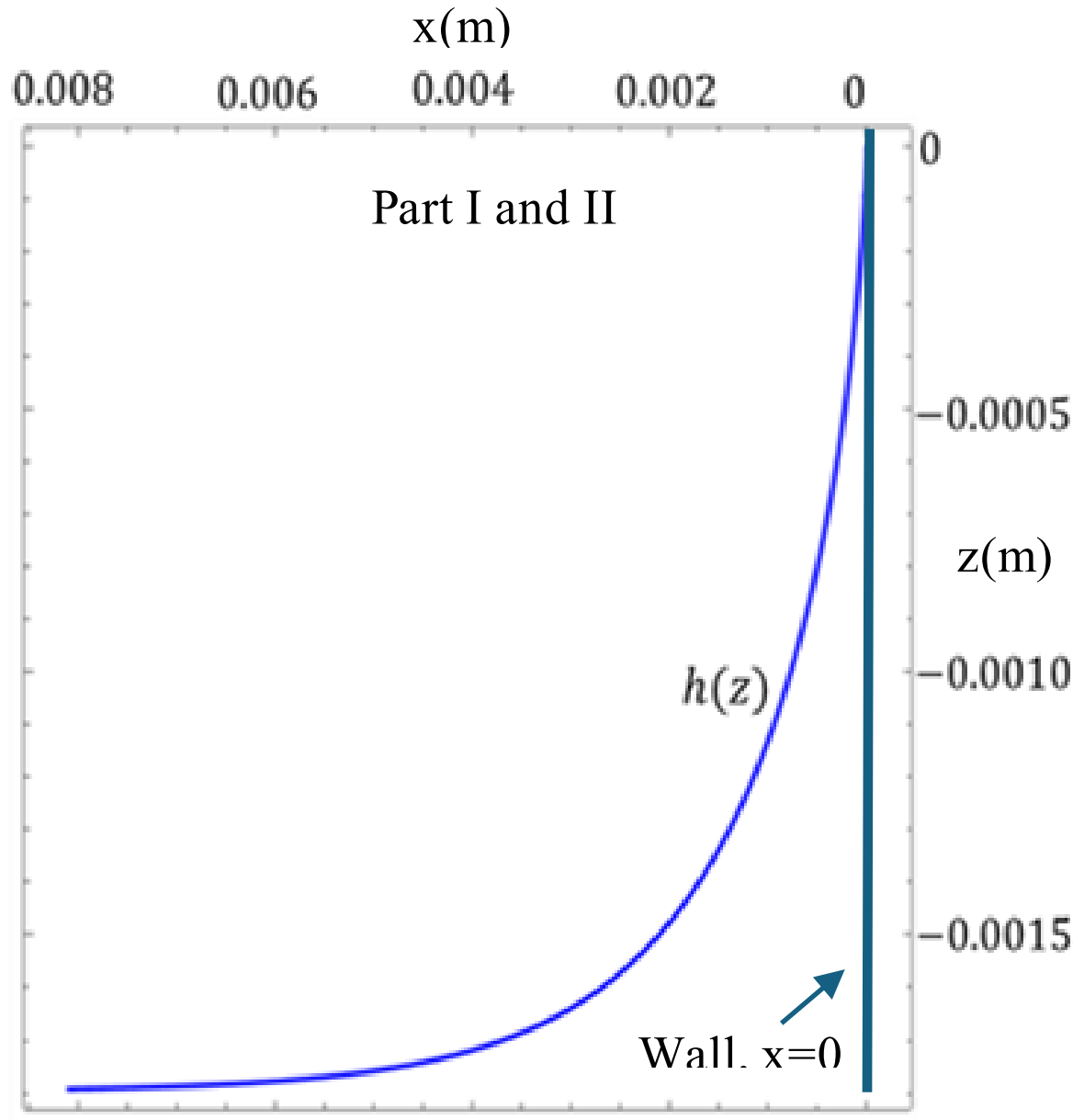

FIG 7. The shape of the meniscus in dimensional variables, $u = 3.2666 \cdot 10^{-4} m/sec$, $h_\infty = 1.0005309 \cdot 10^{-9} m$, $h_{men} = 1.826$ mm.

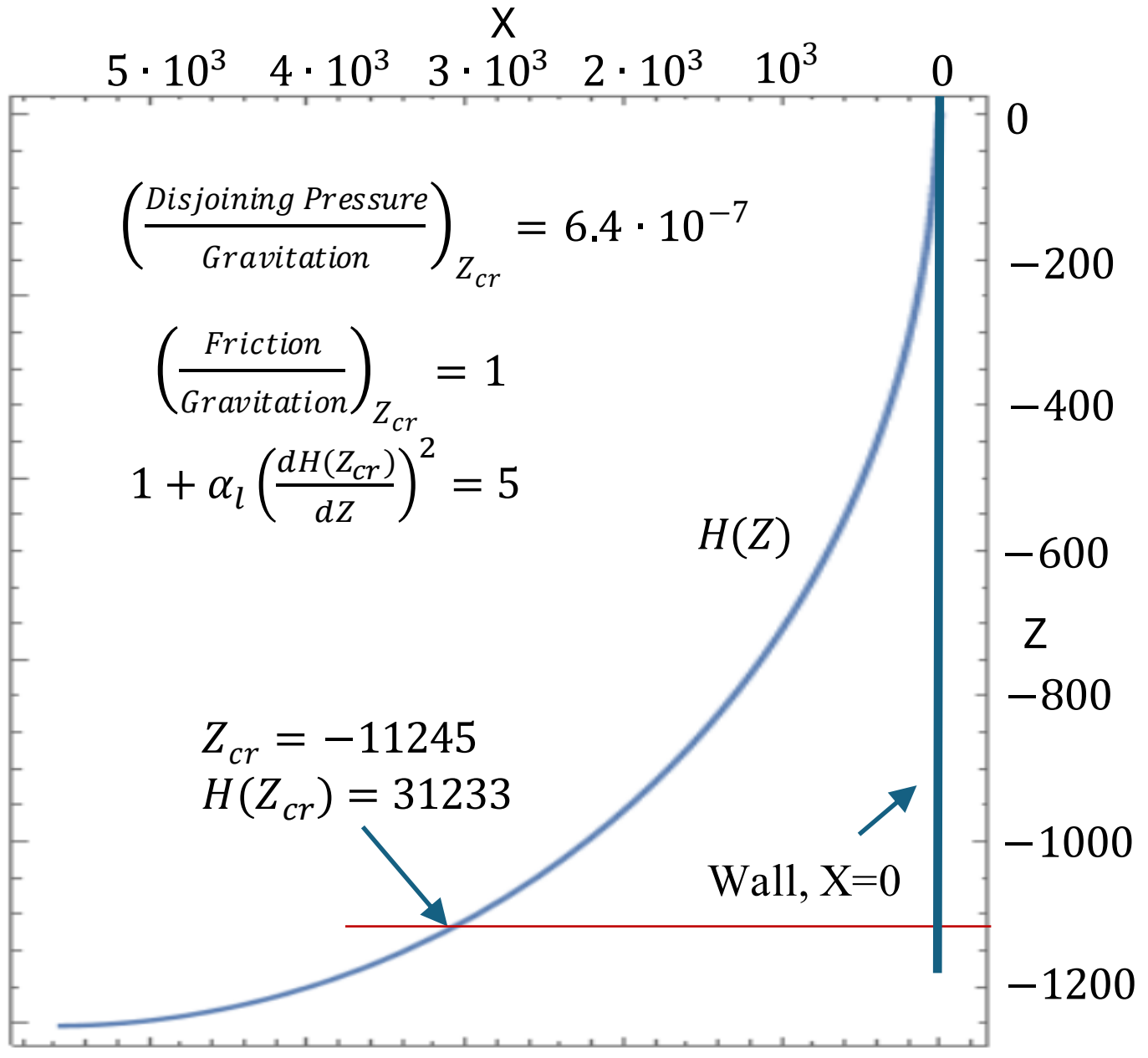

FIG 8. The shape of the meniscus in dimensionless variables, $\alpha_u = 0.043$, $H_\infty = 1.0060125$, Part I.

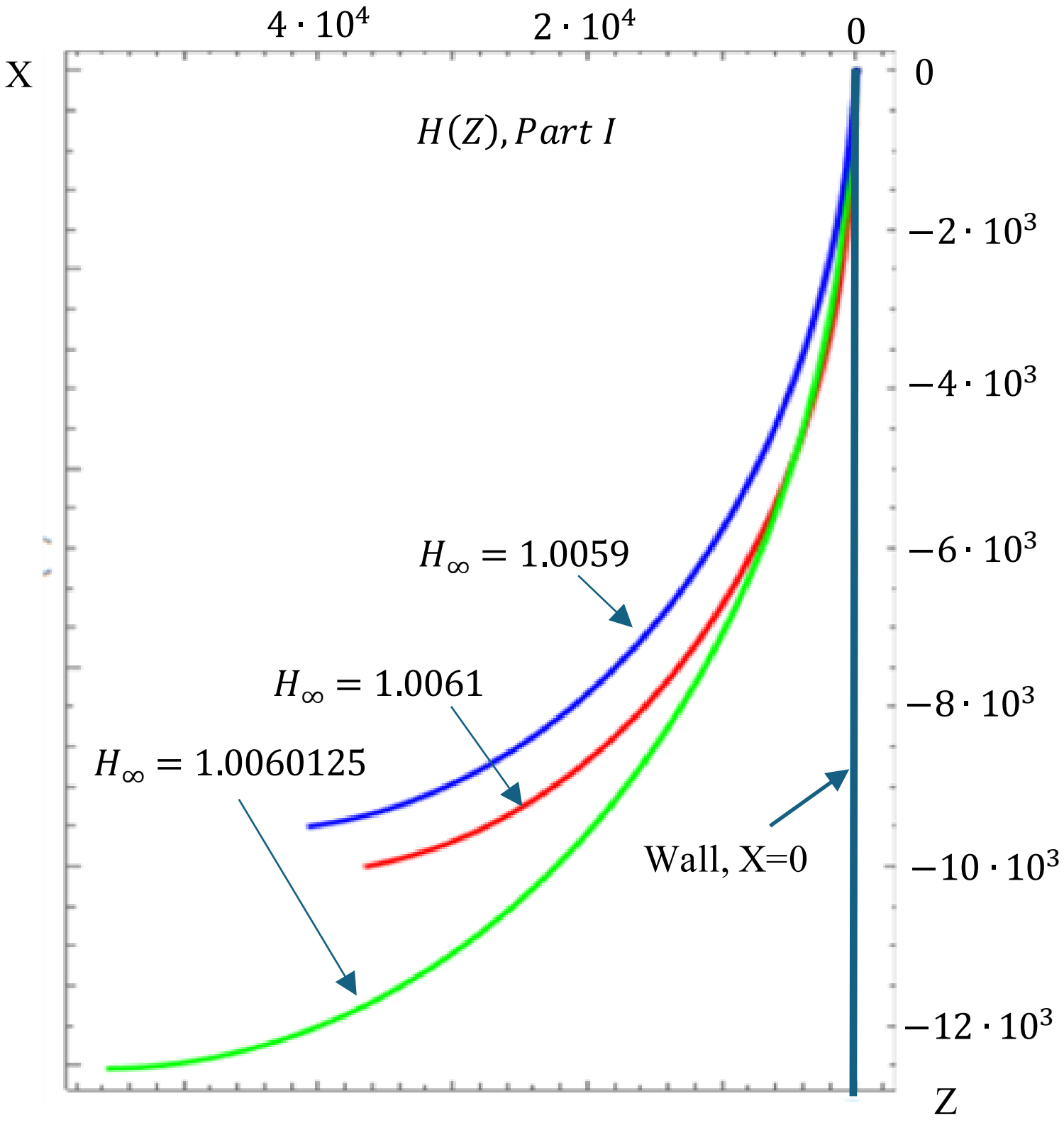

FIG. 9. Solutions of Eq. (8) with boundary condition (12) and $\alpha_u = 4.3827 \cdot 10^{-2}$ for different $H_\infty$; $H_\infty = 1.0060125$ corresponds to the meniscus’s “maximum” width.

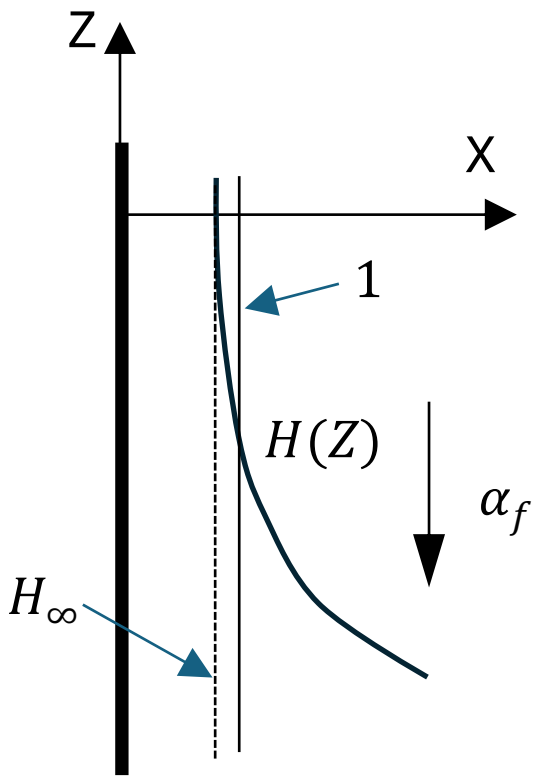

FIG 10. The Schematics of the shape of the meniscus at a stationary wall sufficiently far from the bath in dimensionless variables.

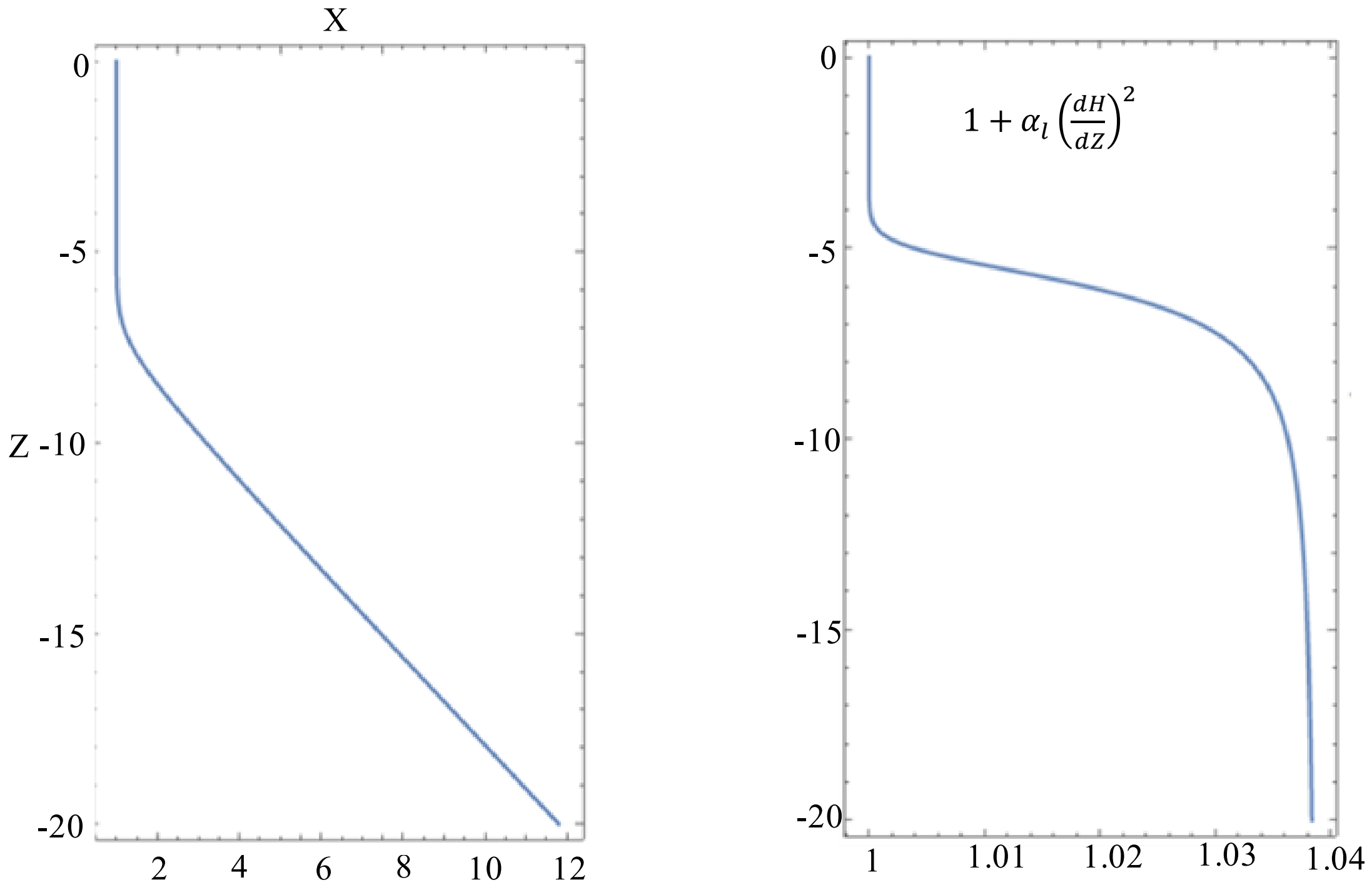

FIG. 11. Shape of the meniscus at the wall in dimensionless variables - A; and the long-wave model parameter – B, $\alpha_u = 0$, $H_\infty = 0.999999$, Part 1**.**

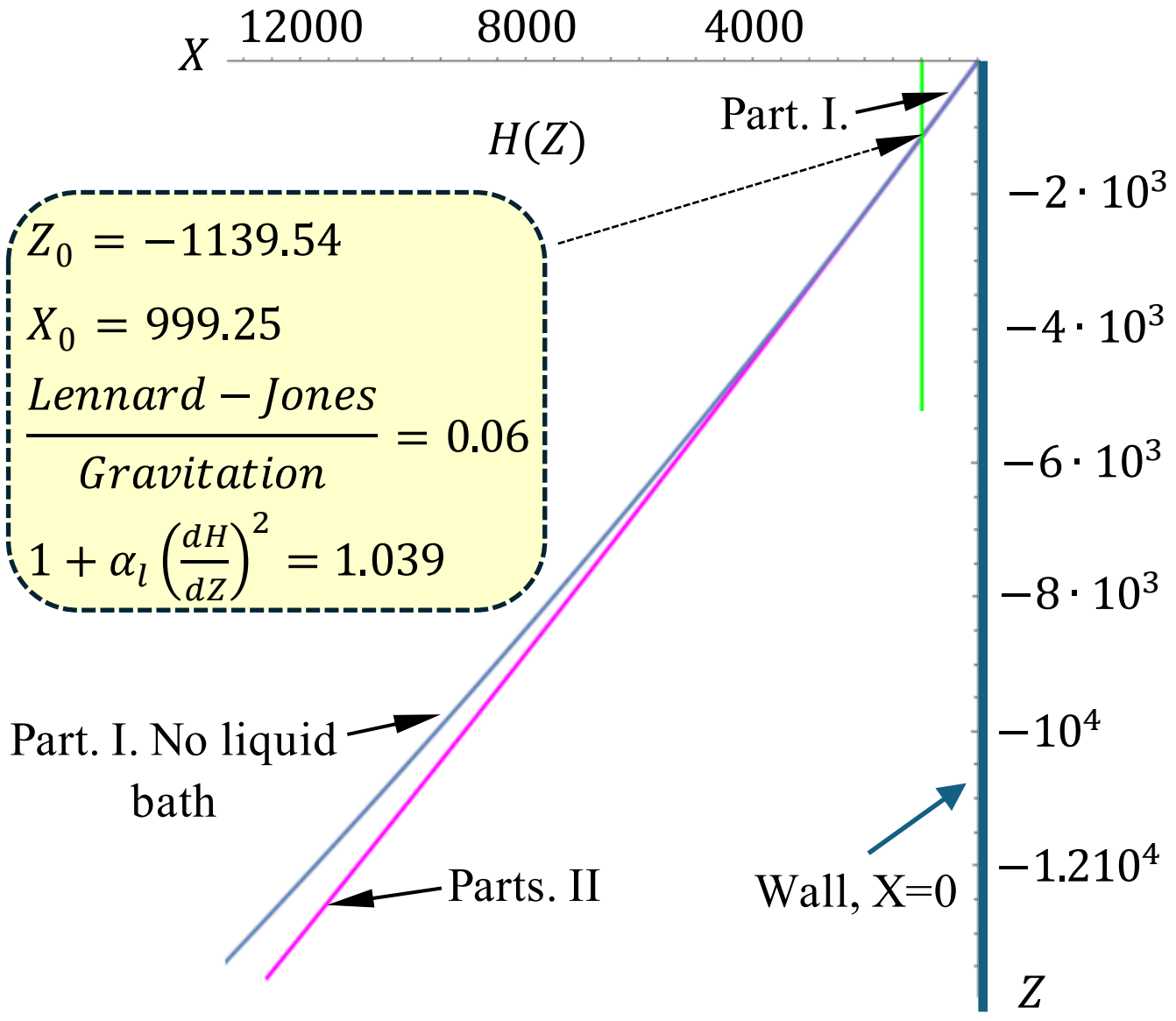

FIG 12. The meniscus shape far from the wall in dimensionless variables, $\alpha_u = 0$, $H_\infty = 0.999999$: Part I - magenta curve and Part 2 – blue curve; $Z_0$ and $X_0$ – the interface between Models I and II; in the yellow box, parameters of the model at the model interface point.

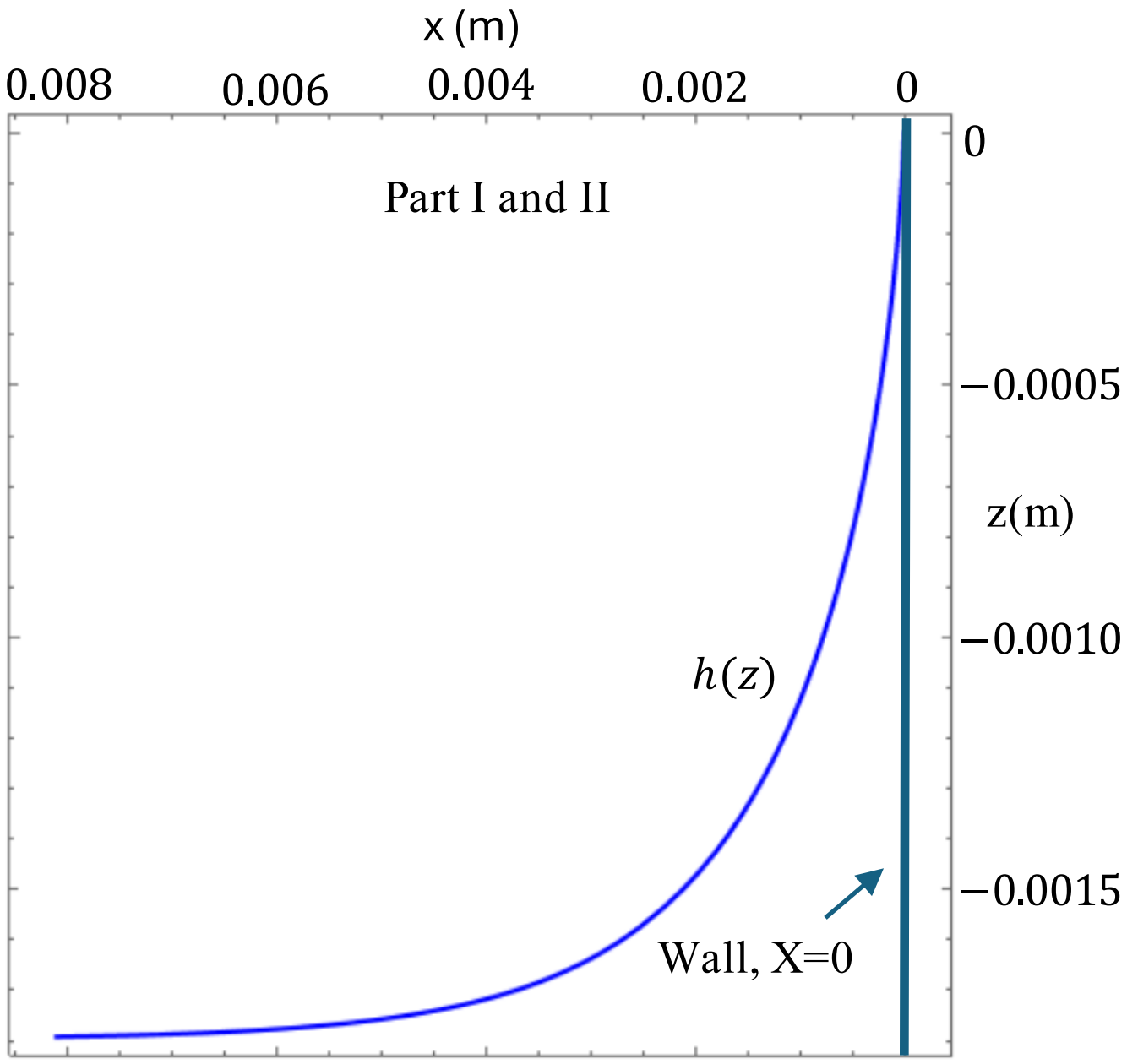

FIG 13. The shape of the meniscus in dimensional variables at the stationary wall, $H_\infty = 0.999999, \; h_{men} = 1.819$ mm.

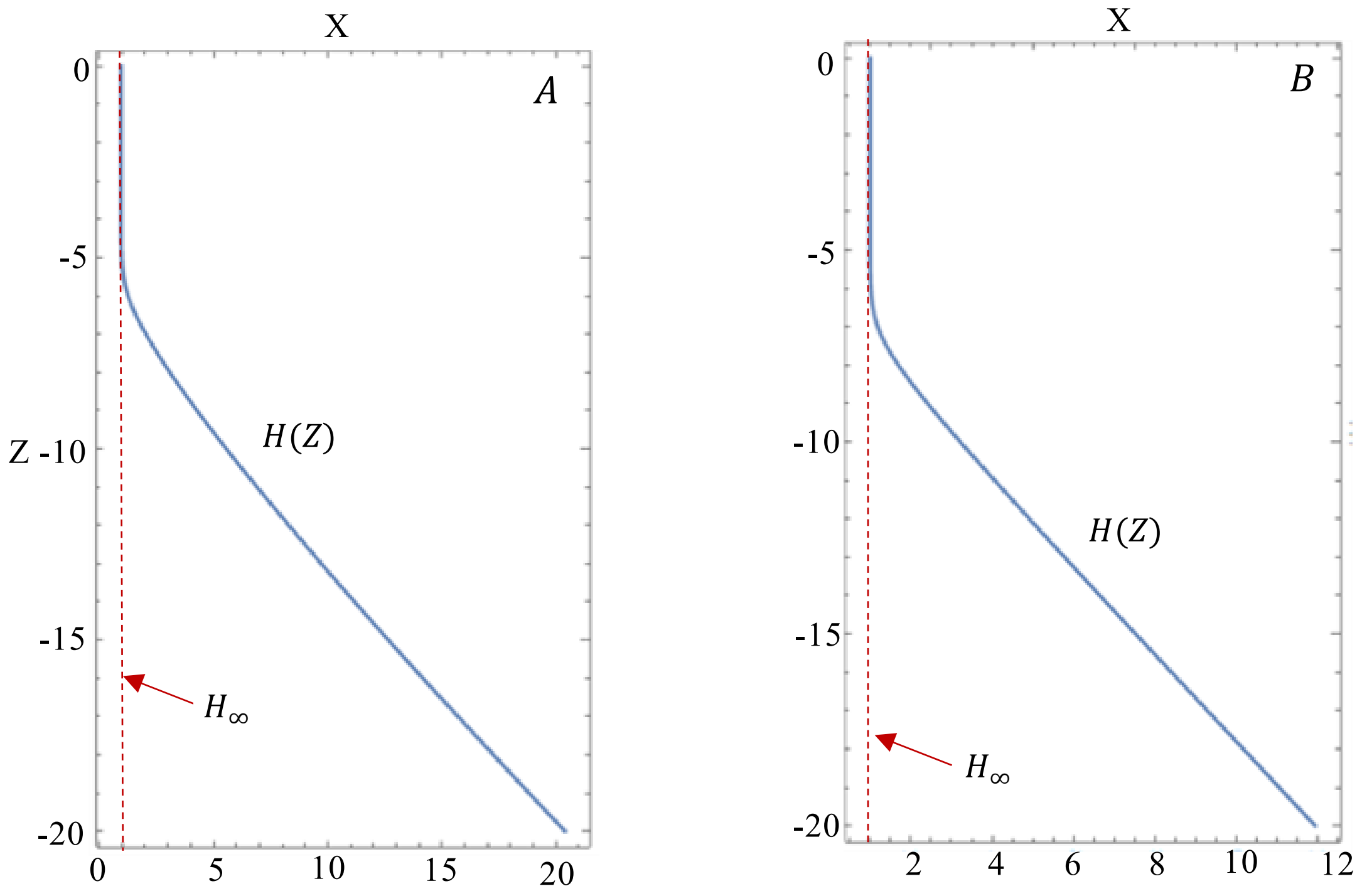

FIG. 14. Shape of the meniscus at the wall in dimensionless variables: A - $\alpha_u = -0.438269$ and $H_\infty = 0.9681677$; and B - $\alpha_u = -0.00438269$ and $H_\infty = 0.9994747$, Part 1**.**

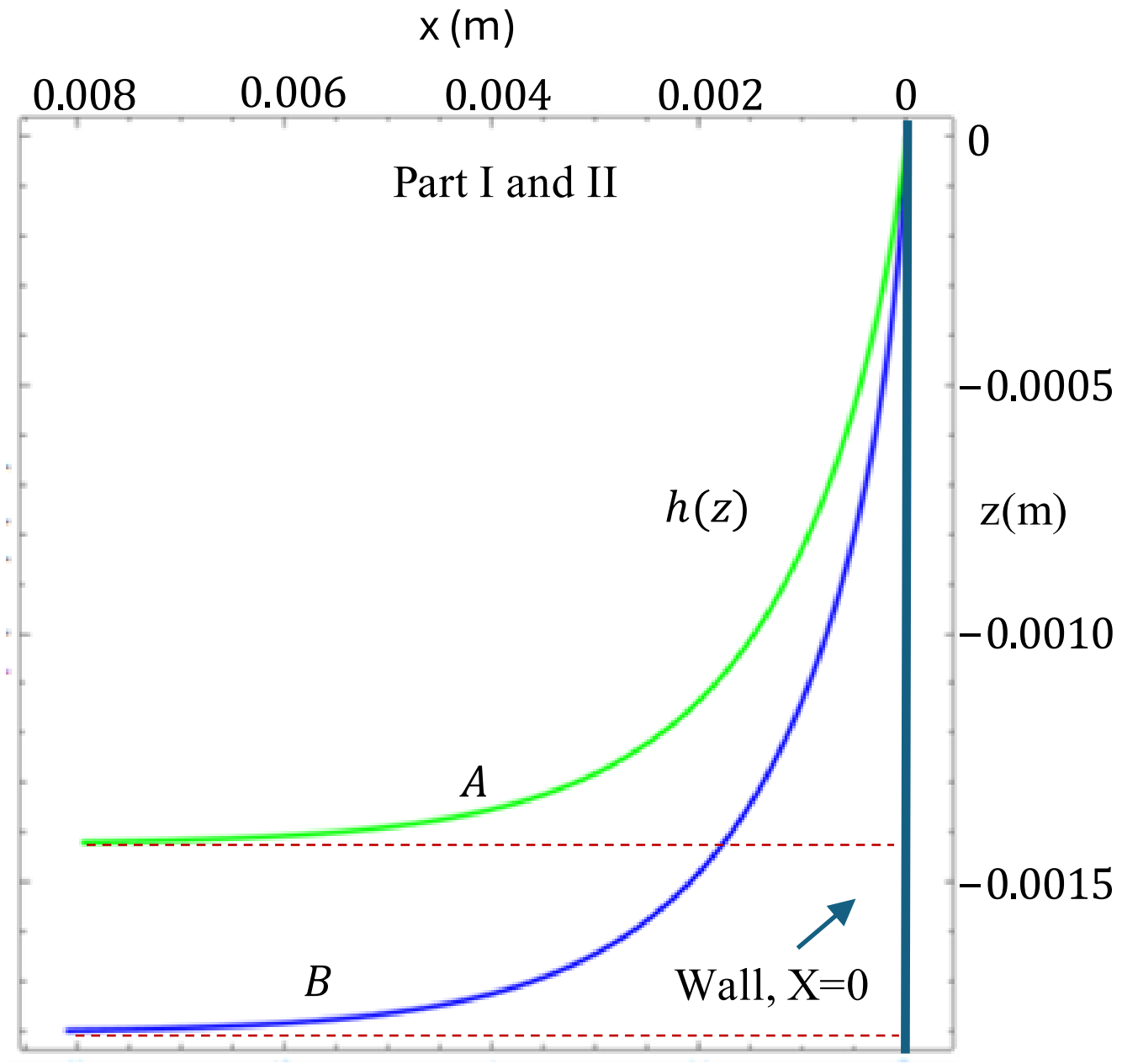

FIG 15. The meniscus shapes for the wall pushing into the liquid bath:
A - $u = -3.26667 \cdot 10^{-2} m/s, h_{men} = 1.416$ mm and $tan(\theta) = 0.59047$;
B - $u = -3.26667 \cdot 10^{-4} m/s, h_{men} = 1.802$ mm and $tan(\theta) = 0.20846$;

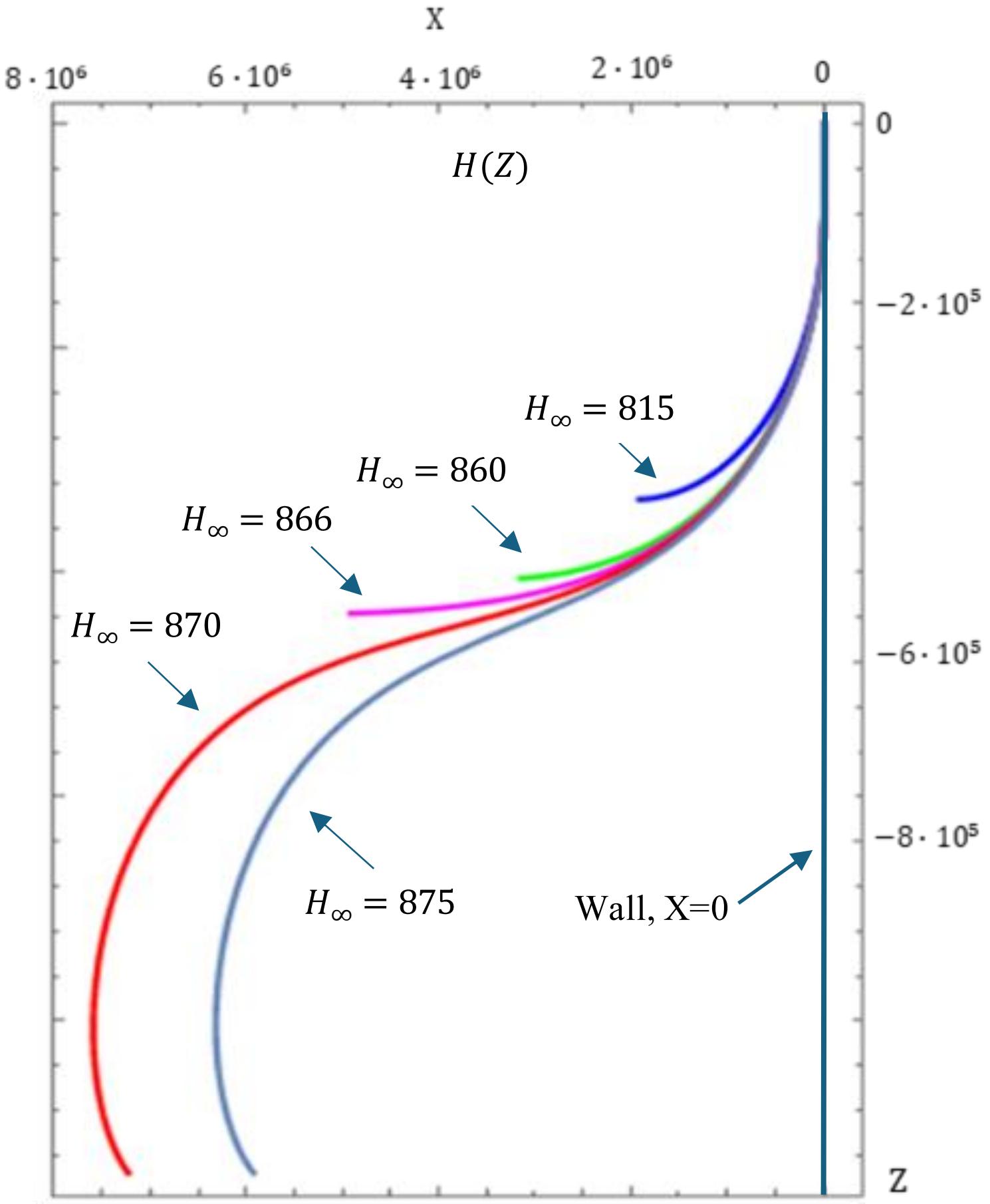

FIG. 16. Solutions of Eq. (21) with boundary condition (12) and $\alpha_u = 4.3827 \cdot 10^{-3}$ for different $H_\infty$; $H_\infty = 866.5$ is the separatrix point: for $H_\infty > 866.5$ the solution has a “droplet” like shape, and for $H_\infty < 866.5$, a “meniscus” like.

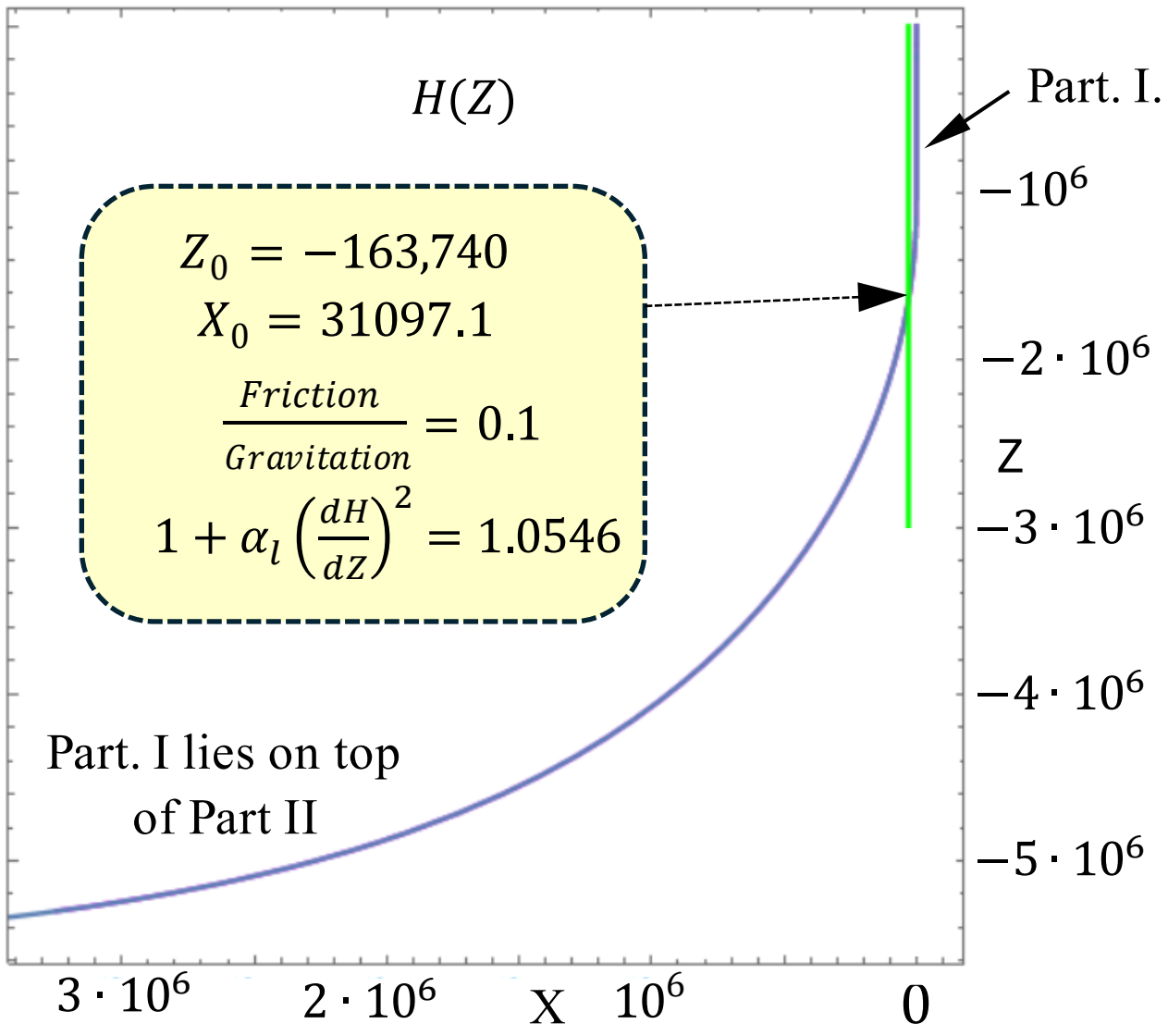

FIG 17. The shape of the meniscus far from the wall in dimensionless variables, $\alpha_u = 4.3827 \cdot 10^{-3}, H_\infty = 866.4$: Part I - magenta curve and Part II – blue curve; they lies on each-other; $Z_0$ and $X_0$ – the interface between Models I and II, Fig. 3; model parameters at the model interface point are in the yellow box.

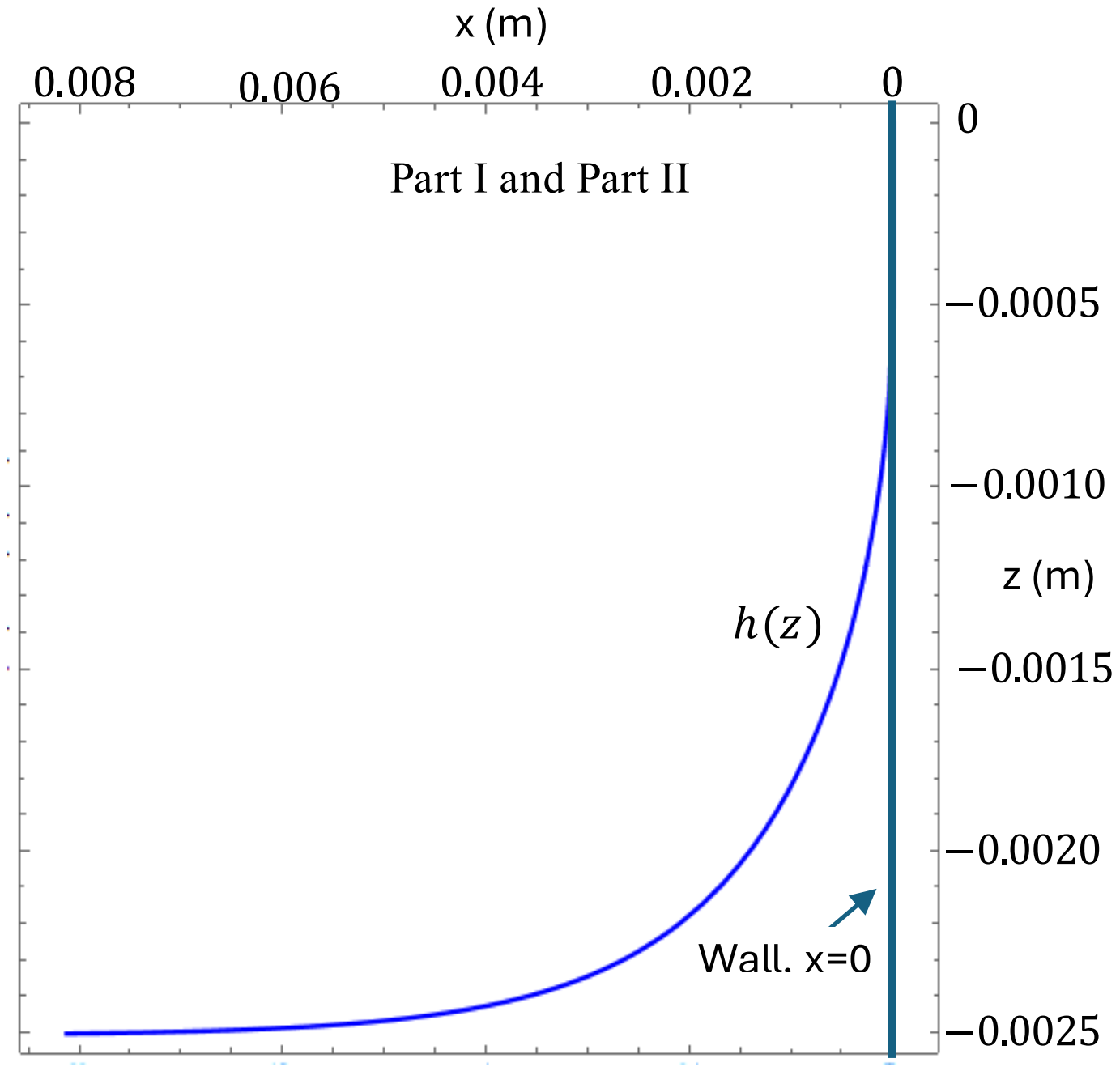

FIG 18. The shape of the meniscus in dimension variables, $u = 3.2666 \cdot 10^{-4}$ m/sec, $h_\infty = 866.4 \cdot 10^{-9} m$, $h_{men} = 2.088$ mm.

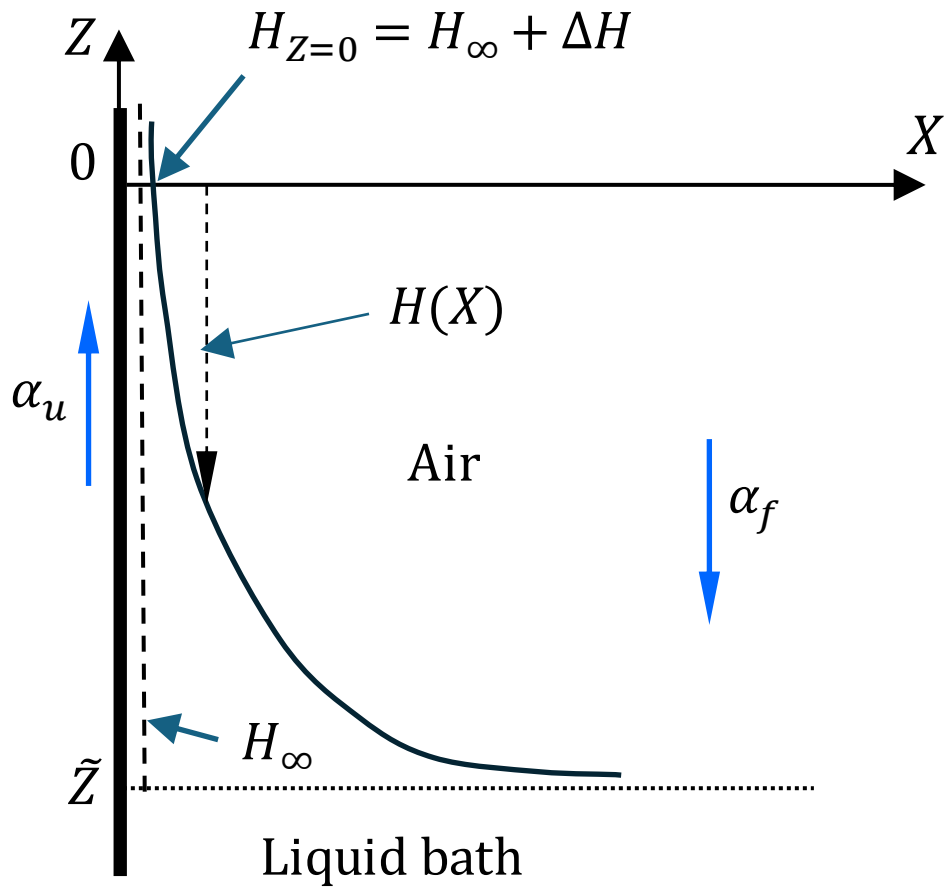

FIG. A1. Schematics of the Landau-Levich-Derjaguin problem in dimensionless variables, $\tilde{Z}$ is the position of the liquid bath. The thickness of the film at $Z = 0$ (position of the liquid surface above the moving substrate) is $H_\infty + \Delta H$.

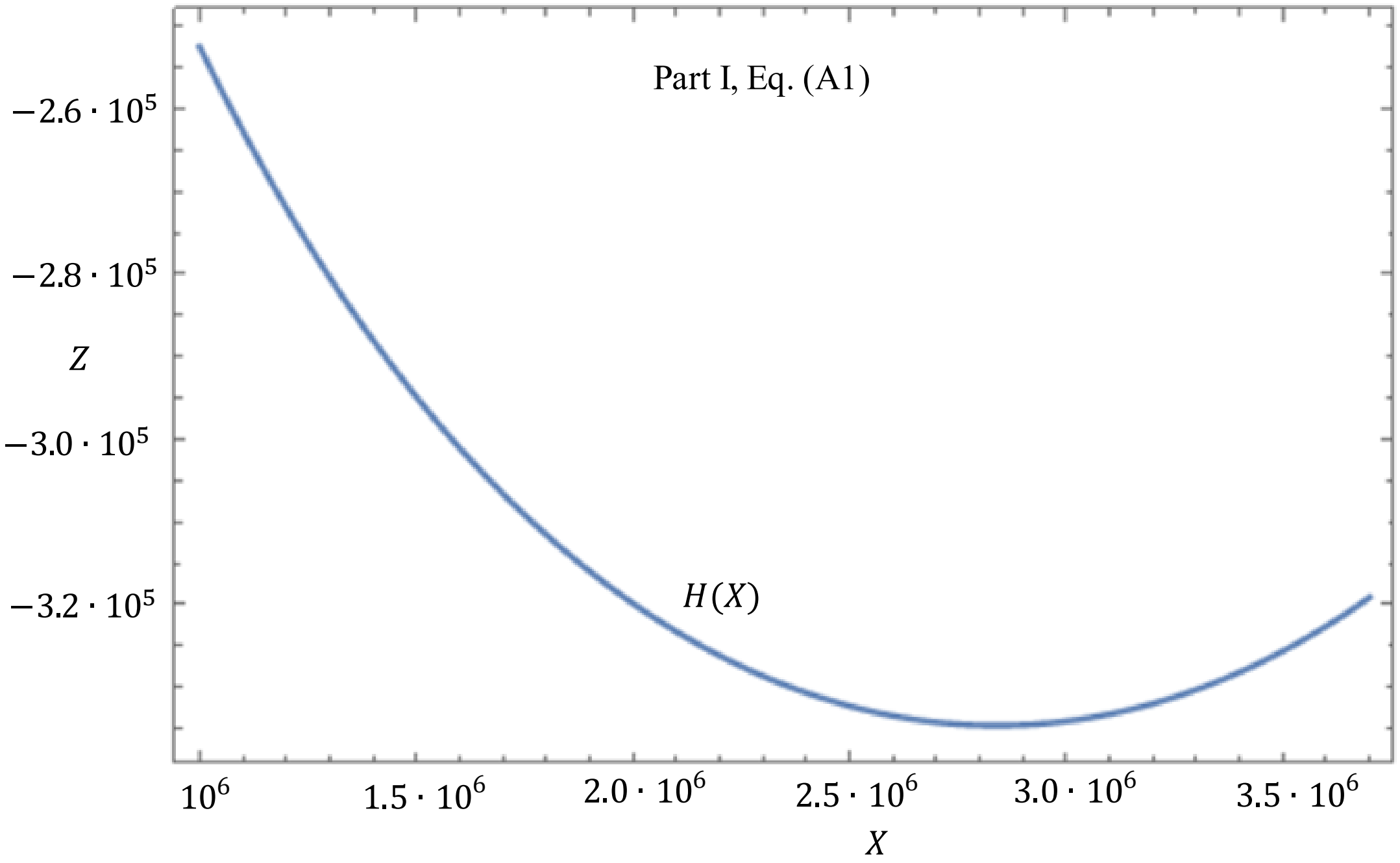

FIG A2. The meniscus shape in dimensionless variables, Part 1, Eq. (A.1): $\alpha_u = 4.3827 \cdot 10^{-3}$, $H_\infty = 1.0005309$; at the minimum of $H(X)$, the meniscus shape has a parabolic form.